\documentclass[11pt,a4paper]{amsart}
\usepackage[utf8]{inputenc}
\usepackage[T1]{fontenc}
\usepackage{lmodern}
\usepackage{amsmath,amssymb,amsthm}
\usepackage[margin=1.1in]{geometry}
\usepackage{microtype,booktabs,array,enumitem,xcolor,needspace}
\DeclareMicrotypeSet*[expansion]{latintext}{encoding=T1,family={rm*,sf*}}
\usepackage[hyphens]{url}
\usepackage{hyperref}
\hypersetup{pdfauthor={Tron Omland},pdftitle={Quantum codes from noncommuting product checks},colorlinks=true,linkcolor=blue!45!black,urlcolor=blue!45!black,citecolor=blue!45!black}

\theoremstyle{plain}
\newtheorem{theorem}{Theorem}[section]
\newtheorem{lemma}[theorem]{Lemma}
\newtheorem{proposition}[theorem]{Proposition}
\newtheorem{corollary}[theorem]{Corollary}
\newtheorem{maintheorem}{Theorem}

\theoremstyle{definition}
\newtheorem{definition}[theorem]{Definition}
\newtheorem{remark}[theorem]{Remark}

\newcommand{\C}{\mathbb{C}}
\newcommand{\T}{\mathbb{T}}
\newcommand{\Z}{\mathbb{Z}}
\newcommand{\F}{\mathbb{F}}
\newcommand{\cH}{\mathcal{H}}
\newcommand{\cV}{\mathcal{V}}
\newcommand{\cP}{\mathcal{P}}
\newcommand{\ket}[1]{\lvert #1\rangle}
\newcommand{\bra}[1]{\langle #1\rvert}
\newcommand{\Kp}{K_{\mathrm{Pauli}}}
\newcommand{\Kssw}{K_{\mathrm{SSW}}}
\DeclareMathOperator{\tr}{tr}
\DeclareMathOperator{\wt}{wt}
\DeclareMathOperator{\diag}{diag}
\DeclareMathOperator{\spn}{span}
\DeclareMathOperator{\Stab}{Stab}
\DeclareMathOperator{\Fix}{Fix}

\setlist{leftmargin=1.6em}

\begin{document}
\raggedbottom

\title[Quantum codes from noncommuting product checks]{Quantum codes from noncommuting product checks}
\author{Tron Omland}
\address{Norwegian National Security Authority (NSM) and Department of Mathematics, University of Oslo, Norway}
\email{tron.omland@gmail.com}
\date{Preliminary version, 31 December 2026}
\keywords{Quantum error correction, nonadditive quantum codes, stabilizer codes, transversal symmetries, group representations, quantum erasure channel}
\subjclass[2020]{81P73, 94B65, 20C35}

\begin{abstract}
We investigate how large a quantum code can be if it is the common fixed space of a group of products of single-qubit unitaries that need not commute.
At distance at least two, commuting checks of this form give only Pauli stabilizer codes up to local unitaries.
For odd $n\ge5$, every such $n$-qubit code of distance at least two and dimension above the Pauli optimum $2^{n-3}$ is locally equivalent to the known code $Q_n$ of dimension $(2^{n-1}-1)/3$, whose two checks generate the symmetric group $S_3$.
Every larger code of distance two at these lengths has at most one nonidentity product check and fills less than half of the common fixed space of its checks.
For codes with exactly one such check we give the sharp dimension bound.
\end{abstract}
\maketitle

\section{Introduction}\label{sec:intro}

Suppose a qubit is lost from a block and its position is known.
A quantum code of distance at least two allows the encoded state to be recovered from the remaining qubits~\cite{GBP}.
This error model also occurs when a physical error can be converted into a detected erasure, as in neutral-atom systems~\cite{WuErasure,ZhangErasure}.
On five qubits the largest Pauli stabilizer code of this kind has dimension four.
It is the joint eigenspace of three commuting Pauli checks, and their measured eigenvalues form the syndrome.
The largest code of any kind has dimension six~\cite{RHSS,Rains2}.
It has no description by checks of a similar form, since the identity is the only product of single-qubit unitaries that fixes all its vectors (Theorem~\ref{thmC}).
Between the two lies the five-dimensional code of~\cite{SSW}, which is the common fixed space of two noncommuting products of single-qubit unitaries~\cite[Example~8]{EKN}.
At a given length, how large can a code correcting one erasure be if it is the common fixed space of such products?

A \emph{product check} is a unitary $u_1\otimes\cdots\otimes u_n$ with $u_j\in U(2)$.
Codes $\cV$ and $\mathcal W$ are \emph{locally equivalent} if $\mathcal W=L\cV$ for a product unitary $L$.
Such a change of local bases sends each check $s$ to $LsL^*$.
For a set $S$ of checks, $\Fix(S)=\{v:sv=v\text{ for all }s\in S\}$ denotes its joint $+1$ eigenspace.
The checks fixing $\cV$ pointwise form its \emph{stabilizer} $\Stab(\cV)$.
The \emph{product-check closure} $\overline{\cV}=\Fix(\Stab(\cV))$, or \emph{check closure}, is the smallest joint eigenspace of product checks containing $\cV$.
We call $\cV$ \emph{full} if $\cV=\overline{\cV}$ and \emph{non-full} if $\cV\subsetneq\overline{\cV}$.
Its \emph{defect} is $\rho(\cV)=\log_2(\dim\overline{\cV}/\dim\cV)$.
A prescribed eigenvalue can be absorbed into a check, so every joint eigenspace of product unitaries is full.

Stabilizer codes are full, and so are the codes of the XS and XP formalisms~\cite{NBV,WBB}, whose checks are products of $X$ and diagonal phases.
We allow arbitrary closed groups of product checks, finite or infinite.
If a product check has order $m$, its eigenvalue can be measured with one ancilla of dimension $m$ and one two-body gate per qubit, as for Pauli checks.
Noncommuting checks have no joint list of eigenvalues, and Section~\ref{sec:operations} describes what replaces it for the codes found here.
The restriction to products is essential, since every code with projection $P$ is the fixed space of the unitary $2P-I$.
Only the checks are generalized here.
The errors are arbitrary, and distance $d$ means as usual that every error on fewer than $d$ qubits is detected.

Codes larger than every stabilizer code are often given by a basis instead of checks.
A codeword stabilized (CWS) code~\cite{CSSZ,CCSSZ} is spanned by Pauli translates of one stabilizer state, and a union stabilizer code~\cite{GR08} by Pauli translates of one stabilizer code.
Different translates have different eigenvalues for the Pauli checks.
Thus such a code is in general a proper subspace of its check closure.
The defect measures how far it is from being determined by its checks.

In this paper, we determine the largest full codes of distance two and the check closures of all larger codes.
At even length Pauli stabilizer codes attain the largest dimension among all codes of distance two.
At every odd length $n\ge5$ larger codes exist~\cite{Rains2,SSW}.
At distance three noncommuting product checks give no gain at any length.
This is proved in the full version~\cite{TIT} and discussed in Section~\ref{sec:larger}.

\subsection{Main results}
The \emph{Pauli optimum} $\Kp(n,d)$ is the largest dimension of a Pauli stabilizer code on $n$ qubits with distance at least $d$.
Then $\Kp(n,2)=2^{n-2}$ for even $n\ge2$ and $\Kp(n,2)=2^{n-3}$ for odd $n\ge3$.

\begin{maintheorem}[Commuting checks, Theorem~\ref{thm:abelian}]\label{thmA}
Let $\cV$ be a joint eigenspace of commuting product unitaries with distance at least two.
Then $\cV$ is a Pauli stabilizer code after a change of local bases.
\end{maintheorem}

So a gain over stabilizer codes requires checks that do not commute.
Put $\omega=e^{2\pi i/3}$ and
\[
 R=\diag(\omega,\omega^2),\qquad A=R^{\otimes n},\qquad B=X^{\otimes n},\qquad Q_n=\Fix\langle A,B\rangle.
\]
The checks satisfy $A^3=B^2=I$ and $BAB=A^{-1}$, so they generate a copy of the symmetric group $S_3$.
For odd $n\ge5$ their common fixed space $Q_n$ has dimension $(2^{n-1}-1)/3$ and distance two.
At length five $A$ fixes the words of weights one and four, and $B$ exchanges complements.
So $Q_5$ is spanned by the five vectors
\[
 \ket{10000}+\ket{01111},\quad\ket{01000}+\ket{10111},\quad\ldots,\quad\ket{00001}+\ket{11110}.
\]

\begin{maintheorem}[Uniqueness, Theorem~\ref{thm:d2}]\label{thmB}
For odd $n\ge5$, every full code of distance at least two and dimension above $2^{n-3}$ is locally equivalent to $Q_n$.
For even $n\ge4$, every full code of distance at least two attaining the Singleton bound $2^{n-2}$ is locally equivalent to $\Fix\langle X^{\otimes n},Z^{\otimes n}\rangle$.
\end{maintheorem}

Thus noncommuting product checks give larger codes than commuting ones at every odd length $n\ge5$, and at distance two they do so only through $Q_n$.
A stabilizer code of dimension $2^{n-3}$ and distance two exists already on $n-1$ qubits.
The code $Q_n$ makes use of the additional qubit.
The ratio $\dim Q_n/\Kp(n,2)$ tends to $4/3$, a gain of $\log_2(4/3)\approx0.415$ encoded qubits.
Among XP checks of precision $N$ this gain occurs exactly when $3$ divides $N$ (Corollary~\ref{cor:D3}).
In particular, it does not occur when $N$ is a power of two.
The gain also requires checks of full weight, since every nonidentity check of $Q_n$ has a nonscalar factor at every qubit (Lemma~\ref{lem:faithful-local}).

The code $Q_5$ is the $((5,5,2))$ code of~\cite{SSW}, and every $Q_n$ belongs to the complement-pair construction given there.
The two checks and the dimension formula are given in~\cite[Example~8]{EKN}.
The codes $Q_n$ are also CWS codes.
They are spanned by $X^x(\ket{0^n}+\ket{1^n})$, where $X^x=\bigotimes_j X^{x_j}$ and the weight of $x$ is congruent to $-n$ modulo three.
The smallest Pauli stabilizer code containing $Q_n$ is the fixed space of $B$ by Corollary~\ref{prop:SQn}.
So $Q_n$ is determined by its product checks but not by its Pauli checks.

At length four the uniqueness in Theorem~\ref{thmB} holds for all $((4,4,2))$ codes~\cite[Theorem~8]{Rains2}.
For every even $n\ge6$, there are codes attaining the Singleton bound that are inequivalent to Pauli stabilizer codes~\cite[Theorem~7]{Rains2}.
By Theorem~\ref{thmB} these codes are non-full.
At odd length the codes of~\cite[Theorem~4]{Rains2} have dimension greater than $\dim Q_n$ for $n\ge5$, as do those of~\cite{SSW} for $n\ge7$.
By Theorem~\ref{thmB} they are proper subcodes of their check closures.

\begin{maintheorem}[Subcodes, Theorem~\ref{thm:subcodes}]\label{thmC}
Let $n\ge5$ be odd and let $\cV$ be a code of distance at least two on $n$ qubits with $\dim\cV>(2^{n-1}-1)/3$.
Then $\rho(\cV)>1$, and $\Stab(\cV)$ has at most two elements.
\begin{enumerate}[label=\textup{(\alph*)}]
\item If $\Stab(\cV)=\{I\}$, then $\overline{\cV}$ is the whole space.
\item Otherwise the nonidentity check becomes $X^{\otimes n}$ after a change of local bases.
Then $\dim\overline{\cV}=2^{n-1}$ and
\[
\dim\cV\le2^{n-2}-\tfrac12\tbinom{n-1}{(n-1)/2}.
\]
For $n\ge7$ the codes of~\cite{SSW} attain this bound.
\end{enumerate}
\end{maintheorem}

So a code larger than $Q_n$ fills less than half of the space determined by its product checks.
For example, $Q_7$ has dimension $21$.
Adjoining $\ket{0^7}+\ket{1^7}$ gives the $((7,22,2))$ code $\cV$ of~\cite{SSW}.
By Theorem~\ref{thmC}, $\Stab(\cV)=\{I,B\}$ and $\overline{\cV}=\Fix(B)$ has dimension $64$.
The $((7,24,2))$ code of~\cite{Rains2} has dimension above the bound in~(b), so it has no nonidentity product check.
As $n$ increases, the codes of~\cite{SSW} have defects tending to one, so the bound $\rho(\cV)>1$ is asymptotically sharp.
As the allowed defect increases, the largest dimension of a code of distance two takes exactly the values $\dim Q_n$, the bound in~(b) and the maximum over all codes (Corollary~\ref{cor:staircase}).

Section~\ref{sec:operations} describes ideal operations on $Q_n$.
The acceptance tests of the two checks commute although the checks do not, and together they use one ancilla qutrit, one reusable ancilla qubit and $3n+1$ two-body gates.
One erasure is undone by measuring the remaining Hamming weight modulo three, a conditional complementation and re-encoding.
The product unitaries preserving $Q_n$ give $2^{n-1}$ logical gates modulo phases.
The code $Q_5$ has been implemented as a CWS code with nuclear magnetic resonance~\cite{ZGZL}.

\subsection{Ideas behind the proofs}
A group of product checks has at each qubit a \emph{local image} in $PU(2)\cong SO(3)$.
If this image fixes an oriented axis, fullness and distance two confine the qubit to a basis state.
Otherwise Schur's lemma makes every error on that qubit detectable.
An abelian local image fixes an oriented axis or is a Klein four-group, which gives Theorem~\ref{thmA}.

For the other two theorems let $\cV$ be any code of distance two and dimension $K>2^{n-3}$, full or not.
Its one-qubit reduced states have rank two.
It follows that a check in $\Stab(\cV)$ with a scalar factor at some qubit is the identity.
So every local image of $\Stab(\cV)$ is a faithful copy of the group.
Two commuting involutions would have anticommuting factors at every qubit, which is impossible at odd length.
This leaves groups of rotations about one axis and dihedral groups of order $2m$ with $m$ odd.
Moreover, the fixed space of a single check of order $m$ has dimension at least $2K$.
In suitable bases it is spanned by the words in one weight class modulo $m$.
If $\Stab(\cV)$ is dihedral of order $2m$, counting these words gives $K<2^{n-1}/m$.
The Pauli optimum is $2^{n-1}/4$, so only $m=3$ remains, and the common fixed space is $Q_n$.

The same normal form shows that a check of order at least three forces $K\le\dim Q_n$.
Hence above this dimension there is at most one nonidentity check, and it is $X^{\otimes n}$ in suitable bases.
The bound in Theorem~\ref{thmC}(b) is the smaller of the numbers of positive and negative eigenvalues of $\sum_jX_j$ on $\Fix(X^{\otimes n})$.

\subsection{Related work}
For commuting products of Hermitian operators, a reduction to Pauli operators is given in~\cite[Sec.~6]{BravyiVyalyi} (see Remark~\ref{rem:abelian}).
Joint eigenspaces of noncommuting operators have been studied as codes in several settings.
Decoherence-free subspaces are described by nonabelian stabilizer groups in~\cite{KBLW}.
For collective noise these groups consist of products of identical single-qubit operators, and the checks $A$ and $B$ have this form.
Joint fixed spaces of unitary matrices with one nonzero entry in each row and column are studied in~\cite{VandenNest}.
In the XS and XP formalisms~\cite{NBV,WBB} the checks are products of $X$ and diagonal phases.
In~\cite{BLM} a code is the fixed space of a finite group, and syndromes are measured by projecting onto isotypic components.
In the proceedings paper~\cite{Omland} we studied the group of all elements of a finite error group that act on a given code by scalars.
It was left open there whether noncommuting checks can give parameters that are unavailable to commuting checks.
Theorems~\ref{thmA} and~\ref{thmB} answer this question for products of single-qubit unitaries at distance two.
We presented them in our talk at the 2026 IEEE Information Theory Workshop~\cite{OmlandITWTalk}.

In the error model of~\cite[Example~8]{EKN} the codes $Q_n$ are weak stabilizer codes in the sense of~\cite{Eidesen}, but not Clifford codes~\cite{Knill,KR2}.
It is noted there that the larger codes of~\cite{SSW} do not fit into a stabilizer framework.
Theorem~\ref{thmC} makes this precise for product checks.
Groups of operators acting on a code by scalars also occur as logical identity groups of XP codes~\cite{WBB} and in the study of strongly nonadditive codes~\cite{RV}.
Codes on which a finite group acts by a fixed phase are studied in~\cite{Jakob} for collective actions on spins and bosonic modes.
Product unitaries preserving a code act on it as transversal logical gates~\cite{ZWHZ,HZHZ,EharaHaruna}, and $\Stab(\cV)$ consists of those that act as the identity.

Noncommuting checks also occur in topological codes.
In a quantum double code~\cite{Kitaev} the checks at a vertex are products of single-qudit unitaries, which do not all commute if the underlying group is nonabelian.
Such codes allow logical gates at every level of the Clifford hierarchy by circuits of constant depth~\cite{WarmanSchaferNamekiPRX,ChengWangWu}.
Checks that contain entangling gates allow transversal logical gates outside the Clifford group~\cite{KobayashiZhuHsin,WarmanSchaferNameki}.
Here we consider only products of single-qubit unitaries, and the gain is in the dimension of the code.

For arbitrary codes of distance two and odd length $n\ge7$ the largest dimension is open.
An upper bound is proved in~\cite{Rains2}, and sharper bounds are given in the preprints~\cite{XiangSeven,XiangCubic}.
Codes of distance two with a continuous group of product symmetries are bounded at every length in~\cite[Sec.~2]{Tiwari}.
The bound in~\cite[Sec.~3.1]{Tiwari} for seven-qubit codes in an eigenspace of a product of Pauli operators is the case $n=7$ of Lemma~\ref{lem:inertia}.
Product symmetries of a hypothetical $((7,25,2))$ code are studied in~\cite{XiangSym}.
Our proofs do not use these preprints.

\subsection{Organization}
Section~\ref{sec:setting} sets up full codes, check closures and local images.
Sections~\ref{sec:abelian}, \ref{sec:classification} and~\ref{sec:subcodes} prove Theorems~\ref{thmA}, \ref{thmB} and~\ref{thmC}.
Section~\ref{sec:Qn} recalls the codes $Q_n$, and Section~\ref{sec:operations} describes their operations.
In Section~\ref{sec:larger} we state results at larger distances and open questions.

\section{Codes, product checks and local images}\label{sec:setting}
\subsection{Distance and the stabilizer benchmark}
Let $\cH=(\C^2)^{\otimes n}$.
A code is a nonzero subspace $\cV\subseteq\cH$, with orthogonal projection $P$.
An operator $a$ is \emph{detectable} if $PaP\in\C P$~\cite{KL}.
The weight of an operator is the number of qubits in its smallest support.
We use
\[
 d(\cV)=\min\{\wt(a):PaP\notin\C P\},\qquad\min\varnothing=\infty.
\]
Thus a one-dimensional code has infinite distance.
The notation $((n,K,d))$ means dimension $K$ and distance at least $d$.
The Pauli operators supported in a set of qubits span all operators supported there, so it suffices to test Pauli errors of weight below $d$.
A code of distance $d$ corrects every erasure of fewer than $d$ qubits~\cite{GBP}.
By the quantum Singleton bound an $((n,K,2))$ code with $n\ge2$ has $K\le2^{n-2}$~\cite{KL,RainsNB}.
For odd $n\ge3$ the stronger bound of~\cite[Theorem~2]{Rains2} is
\begin{equation}\label{eq:rains}
K\le2^{n-2}\Bigl(1-\frac1{n-1}\Bigr).
\end{equation}

A \emph{Pauli stabilizer code} is the joint $+1$ eigenspace of an abelian subgroup of the $n$-qubit Pauli group $\cP_n$ not containing $-I$~\cite{Gottesman,CRSS}.
With $n-k$ independent checks it has dimension $2^k$.
Our benchmark is the largest dimension $\Kp(n,d)$ of a Pauli stabilizer code on $n$ qubits with distance at least $d$.

\begin{lemma}[\cite{CRSS}]\label{lem:benchmark}
$\Kp(n,2)=2^{n-2}$ for even $n\ge2$, and $\Kp(n,2)=2^{n-3}$ for odd $n\ge3$.
\end{lemma}
\begin{proof}
At even length the checks $X^{\otimes n}$ and $Z^{\otimes n}$ attain the Singleton bound.
Adding a fixed qubit gives the odd-length lower bound.
The upper bound follows from~\eqref{eq:rains} since a Pauli stabilizer dimension is a power of two.
\end{proof}

\subsection{Full codes and their check closures}
The product-unitary group $E=U(2)^{\otimes n}\subseteq U(\cH)$ is the image of $U(2)^n$ under the tensor product.
It is compact and contains all scalar unitaries, which we identify with $\T=\{z\in\C:|z|=1\}$.
Local factors are determined up to phases whose product is one.
Qubit permutations are not elements of $E$.

\begin{definition}\label{def:full}
For $S\subseteq E$ and $\lambda:S\to\T$ put
\[
 \cV(S,\lambda)=\{v:sv=\lambda(s)v\text{ for all }s\in S\},\qquad
 \Fix(S)=\cV(S,1).
\]
Since $E$ contains the scalars, $\cV(S,\lambda)=\Fix\{\lambda(s)^{-1}s:s\in S\}$.
For a single operator $s$ we write $\Fix(s)=\Fix(\{s\})$.
\end{definition}

\begin{definition}\label{def:hull}
For a code $\cV$, its stabilizer, canonical scalar group, check closure and defect are
\[
\begin{split}
 \Stab(\cV)&=\{u\in E:uP=P\},\qquad
 S_\cV=\{u\in E:uP=\lambda_\cV(u)P\text{ for some }\lambda_\cV(u)\in\T\},\\
 \overline{\cV}&=\Fix\Stab(\cV),\qquad
 \rho(\cV)=\log_2\frac{\dim\overline{\cV}}{\dim\cV}.
\end{split}
\]
The code is \emph{full} if $\cV=\overline{\cV}$ and \emph{non-full} if $\cV\subsetneq\overline{\cV}$.
It is a \emph{full code of $S$} if $\cV=\cV(S,\lambda)$ for some character $\lambda$.
\end{definition}

\begin{lemma}\label{lem:canonical}
\textup{(i)} $S_\cV$ is a closed subgroup of $E$ containing $\T$, and $\lambda_\cV$ is a continuous character with $\lambda_\cV(cI)=c$.
\textup{(ii)} $S_\cV=\T\times\Stab(\cV)$, so $\overline{\cV}=\cV(S_\cV,\lambda_\cV)$.
\textup{(iii)} Every commutator in $S_\cV$ belongs to $\Stab(\cV)$.
So a scalar commutator is the identity.
\end{lemma}
\begin{proof}
The scalar is unique and equals $\tr(uP)/\tr(P)$.
Multiplication and inversion give the group and character assertions.
The trace formula gives continuity and closedness.
The splitting is $u\mapsto(\lambda_\cV(u)I,\lambda_\cV(u)^{-1}u)$.
A character kills commutators, and a scalar fixing a nonzero vector is one.
\end{proof}

\begin{proposition}\label{prop:galois}
A code $\cV$ is contained in $\cV(S,\lambda)$ if and only if $S\subseteq S_\cV$ and $\lambda=\lambda_\cV|_S$.
The check closure is the smallest full code containing $\cV$, a code is full exactly when it is a full code of some group, and
\[
 S_{\overline{\cV}}=S_\cV,\qquad
 \overline{\overline{\cV}}=\overline{\cV},\qquad
 \cV\text{ full}\ \Longleftrightarrow\ \rho(\cV)=0.
\]
\end{proposition}
\begin{proof}
The first assertion holds by definition.
Hence the check closure is contained in every full code containing $\cV$.
A scalar check on the check closure is a scalar check on $\cV$, and every element of $S_\cV$ acts on the check closure by its prescribed scalar.
The remaining assertions follow.
\end{proof}

Thus $\cV\mapsto\Stab(\cV)$ and $S\mapsto\Fix(S)$ form a Galois connection, and the full codes are its closed subspaces.
A full code $\cV=\cV(S,\lambda)$ has many presentations.
The group $S$ lies in $S_\cV$, often strictly.
For example, on one qubit $\Fix\langle Z\rangle=\C\ket0$ is also fixed by every $\diag(1,e^{it})$.
On a nonzero eigenspace $\lambda(s)=\langle v,sv\rangle$ for a unit vector $v$.
So $\lambda$ is continuous and extends to the closure of $S$ without changing $\cV(S,\lambda)$.
We may therefore take $S$ closed and containing $\T$.
The orthogonal projection is the Haar average
\begin{equation}\label{eq:projection}
 P_{\cV(S,\lambda)}=\int_S\overline{\lambda(s)}s\,ds,
 \qquad\dim\cV(S,\lambda)=\int_S\overline{\lambda(s)}\tr(s)\,ds.
\end{equation}

For $\kappa\ge0$ let
\[
 K_\kappa(n,d)=\max\{\dim\cV:d(\cV)\ge d,\ \rho(\cV)\le\kappa\}.
\]
Let $K_\infty(n,d)$ be the largest dimension of any code on $n$ qubits with distance at least $d$.
Thus $K_0(n,d)$ is the largest dimension of a full code, and
\[
\Kp(n,d)\le K_0(n,d)\le K_\kappa(n,d)\le K_\infty(n,d).
\]

\subsection{Equivalence and restricted checks}
Codes are \emph{equivalent} if $\cV'=L\cV$ with $L=W_\pi(u_1\otimes\cdots\otimes u_n)$, where $u_j\in U(2)$ and $W_\pi$ permutes the qubits.
They are \emph{locally equivalent} if one can take $W_\pi=I$.
Equivalence preserves error weights.
It gives $S_{L\cV}=LS_\cV L^*$ and $\overline{L\cV}=L\overline{\cV}$, hence it preserves distance, fullness and defect.

For a closed subgroup $G\le U(2)$ containing $\T$ put $E_G=G^{\otimes n}$.
A code is \emph{full subject to} $E_G$ if it equals $\cV(S,\lambda)$ for some $S\le E_G$.
Such a code is full.
Examples are the Pauli group $\cP=\langle X,Z\rangle\T$, the groups $\mathrm{XP}_N=\langle X,\diag(1,e^{2\pi i/N})\rangle\T$ of~\cite{WBB}, the one-qubit Clifford group with all phases, and the group of diagonal and antidiagonal unitaries.
Their images in $PU(2)\cong SO(3)$ are the Klein four-group, the dihedral group of order $2N$, the octahedral group and $O(2)$.
Commutators of Pauli strings are $\pm I$.
So by Lemma~\ref{lem:canonical}(iii) the codes that are full subject to $E_\cP$ are exactly the Pauli stabilizer codes.
The smallest Pauli stabilizer code containing $\cV$ is called its \emph{Pauli closure}.

\subsection{Local images}
Let $S\le E$ be closed.
The map $u\mapsto u_j$ is well defined up to scalars.
It gives a homomorphism $\pi_j\colon S\to PU(2)\cong SO(3)$, whose image $S_j$ is the \emph{local image} at qubit $j$.
Up to conjugacy, the closed subgroups of $SO(3)$ are the cyclic groups $C_m$ and $SO(2)$, the dihedral groups $D_m$ of order $2m$ with $m\ge2$ and $O(2)$, the rotation groups $A_4$, $S_4$, $A_5$ of the platonic solids, and $SO(3)$.
For the classification see~\cite[Sec.~3]{Olive}.
Here $D_2$ is the Klein four-group.
A local image is of \emph{axis type} if it fixes an oriented axis, that is, if it is conjugate to a subgroup of $SO(2)$.
Equivalently, its lift to $U(2)$ is reducible.
A half-turn lifts to a unitary with eigenvalues $\mu,-\mu$ and trace zero.
Two half-turns commute if and only if their axes are equal or perpendicular, and in the perpendicular case their lifts anticommute.

\begin{lemma}[Frozen qubits]\label{lem:frozen}
Let $\cV=\cV(S,\lambda)$ have distance at least two.
If $S_j$ is of axis type, then $S_j$ is nontrivial and $\cV=\ket b\otimes\cV'$ for a unit vector $\ket b$ at qubit $j$.
Here $\cV'$ is a full code on the other $n-1$ qubits with $d(\cV')\ge d(\cV)$.
\end{lemma}
\begin{proof}
Choose the local basis at $j$ so that every element of $S$ is diagonal at $j$.
Then $Z_j$ commutes with $S$ and preserves $\cV(S,\lambda)$.
This is where fullness is used.
Detection makes $Z_j$ act on $\cV$ by a scalar, which is $\pm1$.
So $\cV=\ket b\otimes\cV'$ with $\ket b\in\{\ket0,\ket1\}$.
If $S_j$ were trivial, also $X_j$ would preserve $\cV$.
This is impossible, since $X_j$ maps $\ket b\otimes\cV'$ to an orthogonal space.
Each $s\in S$ factors as $s_j\otimes s'$ with $s_j\ket b=\mu_s\ket b$.
So $\cV'$ is the joint eigenspace of the operators $\mu_ss'$ with eigenvalues $\lambda(s)$, and these form a group of product unitaries.
An operator $a$ on the other qubits satisfies $P(I\otimes a)P=\ket b\bra b\otimes P'aP'$, so $d(\cV')\ge d(\cV)$.
\end{proof}

\begin{lemma}[Schur averaging]\label{lem:schur-avg}
Let $\cV=\cV(S,\lambda)$.
If $S_j$ is not of axis type, then $PM_jP=\tfrac12\tr(M)P$ for every operator $M_j$ acting as $M$ on qubit $j$.
In particular, if no local image is of axis type, then $\cV$ has distance at least two.
\end{lemma}
\begin{proof}
For $s\in S$ we have $Ps=\lambda(s)P$ and $s^*P=\overline{\lambda(s)}P$, so $PM_jP=PsM_js^*P$.
Averaging over $S$ replaces $M$ by $\int_Ss_jMs_j^*\,ds$.
The lift of $S_j$ to $U(2)$ is irreducible, so by Schur's lemma this average is $\tfrac12\tr(M)I$.
\end{proof}

\section{Commuting checks}\label{sec:abelian}

\begin{theorem}\label{thm:abelian}
Let $S\le E$ be abelian and let $\cV=\cV(S,\lambda)$ have distance at least two.
After a change of local bases, $\cV=\ket{x_F}\otimes\cV'$, where $\ket{x_F}$ is a computational basis state on a set $F$ of qubits and $\cV'$ is a Pauli stabilizer code on the other qubits.
In particular, $\cV$ is locally equivalent to a Pauli stabilizer code, and $\dim\cV\le\Kp(n,d(\cV))$.
\end{theorem}
\begin{proof}
We may assume that $S$ is closed and contains $\T$.
Let $u=\bigotimes_ju_j$ and $v=\bigotimes_jv_j$ be elements of $S$.
The equality $uv=vu$ gives $u_jv_j=c_jv_ju_j$ for scalars $c_j$.
So every local image $S_j\le SO(3)$ is abelian.

An abelian closed subgroup of $SO(3)$ fixes an oriented axis or is a Klein group.
Indeed, suppose it contains a rotation $g$ by an angle other than $0$ and $\pi$.
An element commuting with $g$ maps the oriented axis of $g$ to itself, since reversing it would conjugate $g$ to $g^{-1}\ne g$.
So the whole group fixes this axis.
Otherwise every nonidentity element is a half-turn.
Two commuting half-turns have equal or perpendicular axes.
So the group is trivial, of order two, or the Klein group of half-turns about three perpendicular axes.

Choose local bases accordingly.
At a qubit whose image fixes an axis all factors are diagonal.
At a qubit with Klein image all factors are scalar multiples of $I$, $X$, $Y$ or $Z$.
Lemma~\ref{lem:frozen} freezes every qubit of the first kind.
Let $F$ be the set of these qubits.
Then $\cV=\ket{x_F}\otimes\cV'$, and $\cV'$ is the joint eigenspace of the restricted operators.
These are scalar multiples of Pauli strings.
They commute, because the diagonal factors on $F$ commute and the original checks commute.
A joint eigenspace of commuting Pauli strings with prescribed phases is a Pauli stabilizer code.
Adding the one-qubit stabilizers $\pm Z_j$ for $j\in F$ shows that $\cV$ is a Pauli stabilizer code in the chosen bases.
\end{proof}

\begin{remark}\label{rem:abelian}
(1) Fullness is essential, since every code is a subcode of the full code $\cH$ of the trivial group.
If a full $((n,K,d))$ code has $d\ge2$ and $K>\Kp(n,d)$, every group presenting it is nonabelian.
The acceptance projections of its checks may still commute, as for $Q_n$ in Section~\ref{sec:operations}.

(2) For commuting products of Hermitian operators with nonzero eigenvalues, a reduction to Pauli operators is given in~\cite[Sec.~6]{BravyiVyalyi}.
At a qubit where all local factors commute, it restricts to a common eigenspace of these factors.
Here the local factors are arbitrary unitaries, and fullness and distance two force such qubits to be frozen.
\end{remark}

\section{The codes \texorpdfstring{$Q_n$}{Qn}}\label{sec:Qn}
Let $n\ge5$ be odd, $\omega=e^{2\pi i/3}$ and $R=\diag(\omega,\omega^2)$.
Put
\[
A=R^{\otimes n},\qquad B=X^{\otimes n},\qquad Q_n=\Fix\langle A,B\rangle.
\]
For a binary word $x$ let $\bar x$ be its complement and $\wt(x)$ its Hamming weight.

\begin{theorem}[\cite{SSW,EKN}]\label{thm:Qn}
The group $\langle A,B\rangle$ is isomorphic to $S_3$, and
\[
Q_n=\spn\{\ket x+\ket{\bar x}:\ \wt(x)\equiv-n\pmod3\}.
\]
It is an $((n,(2^{n-1}-1)/3,2))$ code of distance exactly two.
Its dimension exceeds $\Kp(n,2)=2^{n-3}$, and the ratio increases to $4/3$.
\end{theorem}
\begin{proof}
The relations $A^3=B^2=I$ and $BAB=A^{-1}$ hold since $XRX=R^{-1}$, and the six products $A^aB^b$ are distinct.
On a word of weight $w$ the check $A$ acts by $\omega^{(n-w)+2w}=\omega^{n+w}$.
So the fixed space of $A$ is spanned by the words with $w\equiv-n\pmod3$.
This set is closed under complementation, since $n-w\equiv2n\equiv-n$.
The check $B$ maps $\ket x$ to $\ket{\bar x}$ and $x\ne\bar x$, so its fixed space in this span is spanned by the symmetric pairs.
The dimension follows from~\eqref{eq:projection}.
Since $\tr R=\tr R^2=-1$ and $\tr(R^aX)=0$,
\[
\dim Q_n=\tfrac16\bigl(2^n+2(-1)^n\bigr)=\tfrac{2^{n-1}-1}3.
\]
The images of $R$ and $X$ in $SO(3)$ generate a dihedral group of order six, so $d\ge2$ by Lemma~\ref{lem:schur-avg}.
This can also be seen directly.
A one-qubit $X_j$ or $Y_j$ changes the weight by one and leaves the allowed residue class.
A one-qubit $Z_j$ maps $\ket x+\ket{\bar x}$ to $\pm(\ket x-\ket{\bar x})$, which is orthogonal to $Q_n$.
The operator $Z_1Z_2$ preserves every symmetric pair and acts on it by $(-1)^{x_1+x_2}$.
For $n\ge5$ both signs occur among the allowed words, so $Z_1Z_2$ is not detectable and $d=2$.
Finally $\frac{2^{n-1}-1}{3}\big/2^{n-3}=\frac43-\frac1{3\cdot2^{n-3}}$.
\end{proof}

The code $Q_5$ is the $((5,5,2))$ code of~\cite{SSW}.
It was shown there that the images of $Q_5$ under the weight-one Pauli errors span $Q_5^\perp$.
Hence no $((5,6,2))$ code contains $Q_5$.
More generally, every complement-closed binary code of minimum distance two gives a quantum code spanned by the vectors $\ket x+\ket{\bar x}$~\cite[Lemma~1]{SSW}.
The words of weight congruent to $-n$ modulo three are such a set, so every $Q_n$ is an instance.
For odd $n\ge7$ the codes of~\cite{SSW} use a different word set, given in Remark~\ref{rem:inertia}.
The two checks and the dimension formula for both parities are given in~\cite[Example~8]{EKN}.
Table~\ref{tab:Qn} lists the first dimensions.
Codes of dimensions $100$ and $416$ at lengths nine and eleven are given in~\cite[Sec.~III~A]{RigbyOlivierJarvis}.

\begin{table}[ht]
\caption{Dimensions of codes of distance two at odd length.
The Pauli and $Q_n$ columns give the largest dimensions of full codes with commuting and with arbitrary product checks.
The codes of~\cite{SSW} have dimension $2^{n-2}-\frac12\binom{n-1}{(n-1)/2}$, the largest dimension of a code with a nonidentity product check.
Those of~\cite[Theorem~4]{Rains2} have dimension $3\cdot2^{n-4}$.
The codes in these two columns are not full, except the length-five code of~\cite{SSW}, which equals $Q_5$.
The upper bounds for arbitrary codes are from~\cite[Theorems~2 and~3]{Rains2}.
The preprints~\cite{XiangSeven,XiangCubic} give $25$, $109$, $450$ and $1837$ for $n=7,9,11,13$.}
\label{tab:Qn}
\centering
\small
\renewcommand{\arraystretch}{1.1}
\begin{tabular}{rrrrrr}
\toprule
$n$ & $\Kp(n,2)$ & $\dim Q_n$ & codes of~\cite{SSW} & codes of~\cite{Rains2} & upper bound\\
\midrule
$5$ & $4$ & $5$ & $5$ & $6$ & $6$\\
$7$ & $16$ & $21$ & $22$ & $24$ & $26$\\
$9$ & $64$ & $85$ & $93$ & $96$ & $111$\\
$11$ & $256$ & $341$ & $386$ & $384$ & $460$\\
$13$ & $1024$ & $1365$ & $1586$ & $1536$ & $1877$\\
\bottomrule
\end{tabular}
\end{table}

\section{The classification at distance two}\label{sec:classification}
In this section we classify the full codes above the Pauli optimum.
The results of the first subsection hold for arbitrary codes, full or not.
They are used again in Section~\ref{sec:subcodes}.

\subsection{Codes above \texorpdfstring{$2^{n-3}$}{2(n-3)}}
We first record what distance two implies about a single qubit.

\begin{lemma}[Reduced states]\label{lem:reduced}
Let $n\ge3$ and let $\cV$ be an $((n,K,2))$ code with $K>2^{n-3}$.
Let $j$ be a qubit.
\begin{enumerate}[label=\textup{(\roman*)}]
\item There is a state $\varrho_j$ of rank two on $\C^2$ with $PM_jP=\tr(\varrho_jM)P$ for every operator $M_j$ acting as $M$ on qubit $j$.
\item Let $z\ne\pm I$ be a Hermitian unitary on $\C^2$ and let $\mathcal E\supseteq\cV$ be a subspace invariant under $z_j$.
Then both eigenspaces of $z_j$ in $\mathcal E$ have dimension at least $K$.
\item If $\cV\subseteq\C^2\otimes\mathcal W$, where $\C^2$ is the space of qubit $j$ and $\mathcal W$ is a subspace of the other qubits, then $\dim\mathcal W\ge2K$.
\end{enumerate}
\end{lemma}
\begin{proof}
(i) Detection gives $PM_jP=\varphi(M)P$ for a state $\varphi$ on the $2\times2$ matrices.
Write $\varphi=\tr(\varrho_j\,\cdot\,)$.
Then $\varrho_j$ is the reduced state at $j$ of every unit vector of $\cV$.
If it had rank one, then $\cV=\ket b\otimes\cV'$ for a code $\cV'$ on $n-1$ qubits with the same dimension and distance at least two.
The Singleton bound would give $K\le2^{n-3}$.

(ii) Let $\Pi_\pm=(I\pm z_j)/2$, and let $e_\pm$ be unit eigenvectors of $z$.
By (i), $\|\Pi_\pm v\|^2=\langle e_\pm,\varrho_je_\pm\rangle\|v\|^2>0$ for nonzero $v\in\cV$.
So $\Pi_\pm$ are injective on $\cV$.
They map $\cV$ into the two eigenspaces of $z_j$ in $\mathcal E$.

(iii) Choose the basis $\ket0,\ket1$ at $j$ so that $\varrho_j=\diag(p_0,p_1)$.
Let $(v_a)$ be an orthonormal basis of $\cV$ and write $v_a=\sum_b\sqrt{p_b}\,\ket b\otimes w_{a,b}$ with $w_{a,b}\in\mathcal W$.
Apply (i) to the matrix units $\ket b\bra{b'}$.
This gives $\sqrt{p_bp_{b'}}\langle w_{a,b},w_{a',b'}\rangle=\delta_{aa'}\delta_{bb'}p_b$.
So the $2K$ vectors $w_{a,b}$ are orthonormal.
\end{proof}

\begin{lemma}[Faithful local images]\label{lem:faithful-local}
Let $n\ge3$ and let $\cV$ be an $((n,K,2))$ code with $K>2^{n-3}$.
Put $G=\Stab(\cV)$.
\begin{enumerate}[label=\textup{(\roman*)}]
\item Each homomorphism $\pi_j\colon G\to PU(2)$ is injective.
So every nonidentity product check of $\cV$ has a nonscalar factor at every qubit.
\item If $n$ is odd, then $G$ contains no two distinct commuting involutions.
Its local image at each qubit is a group of rotations about one axis or a dihedral group of order $2m$ with $m\ge3$ odd.
\end{enumerate}
\end{lemma}
\begin{proof}
(i) Suppose that $u\in G$ has a scalar factor at qubit $j$, and write $u=I_j\otimes b$.
If $b$ is nonscalar, diagonalize its factors and pair the basis words that differ at one qubit with a nonscalar factor.
The two words in each pair have different eigenvalues.
Thus $\dim\Fix(b)\le2^{n-2}$.
Since $\cV\subseteq\C^2\otimes\Fix(b)$, Lemma~\ref{lem:reduced}(iii) gives $2K\le2^{n-2}$, a contradiction.
Hence $b$ is a scalar that fixes a nonzero vector, and $u=I$.

(ii) Suppose that $g\ne h$ are commuting involutions in $G$.
By (i) their images at every qubit are distinct commuting half-turns.
So the axes are perpendicular and the factors of $g$ and $h$ anticommute at every qubit.
Since $n$ is odd, $gh=-hg$.
This contradicts $gh=hg$.
The local images are closed, since $G$ is compact.
By the classification of the closed subgroups of $SO(3)$, only the groups of rotations about one axis and the dihedral groups of order $2m$ with $m$ odd contain no two distinct commuting half-turns.
\end{proof}

For an integer $q\ge2$ or $q=\infty$ and an integer $r$, the \emph{weight class} of $r$ modulo $q$ is the set of words $x\in\F_2^n$ with $\wt(x)\equiv r\pmod q$.
Congruence modulo $\infty$ means equality.

\begin{lemma}[One check]\label{lem:onecheck}
Let $n\ge3$ and let $\cV$ be an $((n,K,2))$ code with $K>2^{n-3}$.
Let $u\ne I$ be an element of $\Stab(\cV)$ of order $q$, where $q=\infty$ is allowed.
After a change of local bases,
\[
 u=c\,\diag(1,a)^{\otimes n}
\]
for a phase $c$ and a phase $a$ of order $q$.
The fixed space of $u$ is spanned by the set $T$ of words $x$ with $c\,a^{\wt(x)}=1$.
This set is a weight class modulo $q$, and $|T|\ge2K$.
\end{lemma}
\begin{proof}
By Lemma~\ref{lem:faithful-local}(i) the image of $u$ at each qubit has order $q$.
In eigenbases of the factors, $u=c\bigotimes_j\diag(1,a_j)$ with each $a_j$ of order $q$.
The fixed space of $u$ is spanned by the set $T$ of words with $c\prod_ja_j^{x_j}=1$.
It contains $\cV$ and is invariant under $Z_1$, so Lemma~\ref{lem:reduced}(ii) gives $|T|\ge2K>2^{n-2}$.

Suppose that $a_i\notin\{a_j,a_j^{-1}\}$ for some $i\ne j$.
Then the four numbers $1,a_i,a_j,a_ia_j$ are distinct.
For each assignment of the other bits, at most one assignment of the bits at $i$ and $j$ gives a word of $T$.
This would give $|T|\le2^{n-2}$.
Thus every $a_j$ equals $a_1$ or $a_1^{-1}$.
Exchanging the two basis vectors at a qubit replaces $\diag(1,a_j)$ by $a_j\diag(1,a_j^{-1})$.
After such exchanges all $a_j$ are equal.
\end{proof}

\subsection{Noncommuting checks}

\begin{proposition}\label{prop:nonabelian-closure}
Let $n\ge5$ be odd and let $\cV$ be an $((n,K,2))$ code with $K>2^{n-3}$.
Then $\Stab(\cV)$ is nonabelian if and only if $\cV$ lies in a code locally equivalent to $Q_n$.
In that case this code is the check closure of $\cV$, and $\Stab(\cV)$ is isomorphic to $S_3$.
\end{proposition}
\begin{proof}
Suppose that $G=\Stab(\cV)$ is nonabelian.
By Lemma~\ref{lem:faithful-local}, $G$ is a dihedral group of order $2m$ with $m\ge3$ odd.
Choose a rotation $U\in G$ of order $m$ and an involution $J\in G$ with $JUJ=U^{-1}$.
They generate $G$.
By Lemma~\ref{lem:onecheck} we may assume that $U=c\,\diag(1,a)^{\otimes n}$ with $a$ of order $m$.
Each factor of $J$ conjugates $\diag(1,a)$ to a multiple of its inverse, and $a\ne a^{-1}$.
Hence each factor of $J$ is antidiagonal.
A diagonal change of basis at each qubit makes it a multiple of $X$, and then $J=\pm X^{\otimes n}$.
Conjugating by $Z_1$ if needed gives $J=X^{\otimes n}$.

Let $T$ be the set of words fixed by $U$.
It is the weight class of some $w$ modulo $m$.
Since $J$ maps $\Fix(U)$ onto $\Fix(U^{-1})=\Fix(U)$, the set $T$ is closed under complementation.
This gives $2w\equiv n\pmod m$.
The vectors $\ket x+\ket{\bar x}$ with $x\in T$ span $\Fix(G)$, so $K\le\dim\Fix(G)=|T|/2$.

We now count the words in $T$.
Put $\zeta=e^{2\pi i/m}$.
The roots-of-unity filter gives $|T|=\frac1m\sum_{k=0}^{m-1}\zeta^{-kw}(1+\zeta^k)^n$.
Write $1+\zeta^k=2\cos(\pi k/m)e^{\pi ik/m}$.
Since $(n-2w)/m$ is an odd integer, the $k$th term has phase $(-1)^k$ apart from the sign of the cosine.
Pairing $k$ with $m-k$ gives
\begin{equation}\label{eq:cosine}
\frac{|T|}2=\frac{2^{n-1}}m\Bigl(1+2\sum_{k=1}^{(m-1)/2}(-1)^k\cos^n\frac{\pi k}m\Bigr).
\end{equation}
The numbers $\cos^n(\pi k/m)$ in this sum are positive and strictly decreasing in $k$.
So the alternating sum is negative and $K\le|T|/2<2^{n-1}/m$.
For $m\ge5$ this contradicts $K>2^{n-3}$.
Hence $m=3$ and $w\equiv-n\pmod3$.
Then $\Fix(G)=Q_n$ and $G=\langle A,B\rangle$ in these bases.

Conversely, suppose that $\cV\subseteq LQ_n$ for a product unitary $L$.
Then $\Stab(\cV)$ contains $L\langle A,B\rangle L^*$ and is nonabelian.
By the first part it has order six, so this inclusion is an equality and $\overline{\cV}=LQ_n$.
\end{proof}

\begin{corollary}\label{prop:SQn}
For every odd $n\ge5$, $\Stab(Q_n)=\langle A,B\rangle$ and $S_{Q_n}=\T\langle A,B\rangle$.
In particular, the Pauli closure of $Q_n$ is $\Fix(B)$.
\end{corollary}
\begin{proof}
The group $\Stab(Q_n)$ contains $\langle A,B\rangle$ and has order six by Proposition~\ref{prop:nonabelian-closure}.
The second equality follows from Lemma~\ref{lem:canonical}(ii).
The Pauli operators in $S_{Q_n}$ are the scalar multiples of $I$ and $B$.
\end{proof}

For products of elements of the group generated by $X$ and $\diag(1,\omega)$, the operators preserving $Q_n$ are determined in~\cite[Example~8]{EKN}.
The corollary shows that no further product unitary of any kind acts on $Q_n$ as a scalar.
By Theorem~\ref{thm:abelian} the code $Q_n$ has no presentation by commuting product checks.

\begin{theorem}\label{thm:d2}
\textup{(i)} Let $n\ge5$ be odd.
Up to local equivalence, $Q_n$ is the only full code of distance at least two and dimension above $2^{n-3}$.
Hence $K_0(n,2)=(2^{n-1}-1)/3$.

\textup{(ii)} Let $n\ge4$ be even.
Then $K_0(n,2)=K_\infty(n,2)=\Kp(n,2)=2^{n-2}$.
Up to local equivalence, $\Fix\langle X^{\otimes n},Z^{\otimes n}\rangle$ is the only full code of distance at least two and dimension $2^{n-2}$.
\end{theorem}
\begin{proof}
(i) Let $\cV$ be a full code of distance at least two with $\dim\cV>2^{n-3}$.
If $\Stab(\cV)$ were abelian, Theorem~\ref{thm:abelian} would give $\dim\cV\le\Kp(n,2)=2^{n-3}$.
So $\Stab(\cV)$ is nonabelian.
By Proposition~\ref{prop:nonabelian-closure} the check closure of $\cV$ is locally equivalent to $Q_n$.
Since $\cV$ is full, it equals its check closure.
The dimension is given in Theorem~\ref{thm:Qn}.

(ii) The three equalities follow from the Singleton bound and Lemma~\ref{lem:benchmark}.
Let $\cV$ be a full code of distance at least two and dimension $2^{n-2}$, and put $G=\Stab(\cV)$.
Suppose that $G$ contains an element of order $q\ge3$ or of infinite order.
By Lemma~\ref{lem:onecheck} some weight class modulo $q$ has at least $2^{n-1}$ elements.
Fix all but four bits of a word.
The remaining sixteen choices change the weight by $i\in\{0,\ldots,4\}$, and $i$ occurs $\binom4i$ times.
Two values of $i$ are congruent modulo $q$ only for the pairs $\{0,3\}$, $\{1,4\}$ and $\{0,4\}$.
So a weight class contains at most six of these sixteen words, a contradiction.

Thus every nonidentity element of $G$ is an involution, and $G$ is abelian.
By Lemma~\ref{lem:faithful-local}(i) the images of these involutions at each qubit are distinct commuting half-turns.
So there are at most three of them.
Each has trace zero and hence a fixed space of dimension $2^{n-1}$.
Since $\Fix(G)=\cV$ has dimension $2^{n-2}$, the group $G$ consists of $I,g,h,gh$ for two involutions $g$ and $h$.
Their images at each qubit are half-turns about perpendicular axes.
Choose local bases in which the factors of $g$ and $h$ are multiples of $X$ and $Z$.
Then $g=\pm X^{\otimes n}$ and $h=\pm Z^{\otimes n}$, and conjugating by $Z_1$ and by $X_1$ removes the signs.
\end{proof}

\subsection{Restricted check groups}

\begin{corollary}\label{cor:D3}
Let $G\le U(2)$ be closed and contain $\T$, and let $n\ge5$ be odd.
There is a code of distance at least two and dimension above $2^{n-3}$ that is full subject to $E_G$ if and only if the image of $G$ in $SO(3)$ contains a dihedral group of order six.
In that case the largest such code has dimension $(2^{n-1}-1)/3$.
\end{corollary}
\begin{proof}
The images of $R$ and $X$ generate a dihedral group of order six, and all such subgroups of $SO(3)$ are conjugate.
If the image of $G$ contains one, choose $w\in U(2)$ and $g_1,g_2\in G$ with $wg_1w^*\in\T R$ and $wg_2w^*\in\T X$.
Then $(w^*)^{\otimes n}Q_n$ is a full code of $\langle g_1^{\otimes n},g_2^{\otimes n}\rangle\T\le E_G$.
Conversely, let $\cV$ be full subject to $E_G$ with dimension above $2^{n-3}$.
By Theorem~\ref{thm:d2} it equals $LQ_n$ for a product unitary $L$.
A group $S\le E_G$ with $\cV=\cV(S,\lambda)$ lies in $L\,\T\langle A,B\rangle L^*$ by Corollary~\ref{prop:SQn}.
It must map onto $S_3$, since every proper subgroup of $\langle A,B\rangle$ has a larger fixed space.
So at each qubit the image of $G$ contains a conjugate of the dihedral group generated by the images of $R$ and $X$.
\end{proof}

For the XP groups of precision $N$ the image is the dihedral group of order $2N$.
So for odd $n\ge5$ full XP codes of distance two can exceed $\Kp(n,2)$ exactly when $3\mid N$.
In particular, this is impossible for $N=2^k$.
The group of diagonal and antidiagonal unitaries and the one-qubit Clifford group both contain the required dihedral group modulo phases.

\section{Codes larger than \texorpdfstring{$Q_n$}{Qn}}\label{sec:subcodes}
Let $n\ge5$ be odd.
By Theorem~\ref{thm:d2} a code of distance two that is larger than $Q_n$ is a proper subspace of its check closure.
We now determine the possible check closures.

\subsection{Two counting lemmas}

\begin{lemma}[Weight classes]\label{lem:classes}
Let $n\ge5$ be odd.
Every weight class modulo $q\ge3$ has at most $(2^n+1)/3$ elements.
\end{lemma}
\begin{proof}
For $q=3$ the roots-of-unity filter gives $\frac13\bigl(2^n+2\cos(\pi(n-2r)/3)\bigr)$ elements, since $1+\omega=e^{\pi i/3}$.
As $n-2r$ is odd, the cosine is $\tfrac12$ or $-1$.
Let $q\ge4$.
Fix the last $n-5$ bits of a word.
The $32$ choices of the first five bits give weights $w_0+i$ with $0\le i\le5$, and the value $i$ occurs $\binom5i$ times.
Two values of $i$ are congruent modulo $q$ only for the pairs $\{0,4\}$, $\{1,5\}$ and $\{0,5\}$.
So at most $10$ of the $32$ choices lie in a given class.
The class has at most $10\cdot2^{n-5}<2^n/3$ elements.
\end{proof}

\begin{lemma}[Inertia bound]\label{lem:inertia}
Let $n\ge3$ be odd and let $\cV\subseteq\Fix(X^{\otimes n})$ be a code of distance at least two.
Then
\[
\dim\cV\le\Kssw(n):=2^{n-2}-\tfrac12\tbinom{n-1}{(n-1)/2}.
\]
\end{lemma}
\begin{proof}
Let $\cH_+$ be the fixed space of $X^{\otimes n}$.
It is spanned by the vectors $H^{\otimes n}\ket y$ with $\wt(y)$ even, where $H$ is the Hadamard matrix.
Detection gives $PX_jP=c_jP$ with real $c_j$.
For a sign vector $\epsilon\in\{\pm1\}^n$ with $\prod_j\epsilon_j=1$ put
\[
A_\epsilon=\sum_j\epsilon_jX_j,\qquad\lambda_\epsilon=\sum_j\epsilon_jc_j,
\]
so that $PA_\epsilon P=\lambda_\epsilon P$.
Each $A_\epsilon$ preserves $\cH_+$.
Let $f$ be the indicator vector of the sites with $\epsilon_j=-1$ and put $Z^f=\bigotimes_j Z^{f_j}$.
Then $A_\epsilon=Z^fA_{\mathbf1}Z^f$, and $Z^f$ preserves $\cH_+$ since $\wt(f)$ is even.
So all $A_\epsilon$ have the same spectrum on $\cH_+$ as $A_{\mathbf1}$.
This spectrum consists of the numbers $n-2w$ for even $w$, with multiplicity $\binom nw$.
They are nonzero since $n$ is odd.

Let $M$ be a Hermitian operator on $\cH_+$ with $PMP=\lambda P$.
Then $M$ has at least $K=\dim\cV$ eigenvalues in $(-\infty,\lambda]$ and at least $K$ eigenvalues in $[\lambda,\infty)$, counted with multiplicity.
Indeed, if fewer than $K$ eigenvalues were at most $\lambda$, the spectral subspace of $(\lambda,\infty)$ would have dimension above $\dim\cH_+-K$.
It would contain a unit vector $v\in\cV$, and then $\langle v,Mv\rangle>\lambda$.
The other case is the same.

Each $\epsilon_j$ takes both signs equally often on these sign vectors, so the average of $\lambda_\epsilon$ is zero.
So $\lambda_\epsilon\le0$ for some $\epsilon$ and $\lambda_{\epsilon'}\ge0$ for some $\epsilon'$.
Hence $K$ is at most the number of negative eigenvalues of $A_{\mathbf1}$ on $\cH_+$, and at most the number of positive ones.
These numbers are
\[
\sum_{\substack{w\text{ even}\\ w>n/2}}\binom nw
\qquad\text{and}\qquad
\sum_{\substack{w\text{ even}\\ w<n/2}}\binom nw.
\]
Their sum is $2^{n-1}$.
Since $\binom nw=\binom n{n-w}$, their difference is, up to sign, $\sum_{w<n/2}(-1)^w\binom nw=\pm\binom{n-1}{(n-1)/2}$.
The smaller one is $\Kssw(n)$.
\end{proof}

\begin{remark}\label{rem:inertia}
(1) For $n=7$ the bound $\Kssw(7)=22$ is proved in~\cite[Sec.~3.1]{Tiwari} by the same argument, including the average over sign vectors.

(2) For codes spanned by vectors $\ket x+\ket{\bar x}$ the lemma is a statement about sets of binary words.
Such a code has distance at least two if no two words in its complement-closed support differ in one position.
Up to complements these words form an independent set in the folded cube, and the bound is the inertia bound of~\cite{Cvetkovic} (see~\cite[Lemma~4.3.2]{Rooney}).
The argument above is its version for compressions.

(3) The codes of~\cite[Sec.~II]{SSW} are spanned by the vectors $\ket x+\ket{\bar x}$ with $\wt(x)<n/2$ and $\wt(x)\equiv(n-3)/2\pmod2$.
They have dimension $\Kssw(n)$.
Thus they have the largest dimension among codes of distance at least two contained in $\Fix(X^{\otimes n})$.
For $n\equiv1\pmod4$ the corresponding assertion for the star graph is stated in~\cite[after Eq.~(6)]{YCO}.
\end{remark}

\subsection{The check closures}

\begin{theorem}\label{thm:subcodes}
Let $n\ge5$ be odd and let $\cV$ be a code of distance at least two on $n$ qubits.
\begin{enumerate}[label=\textup{(\roman*)}]
\item If $\Stab(\cV)$ contains an element of order at least three or of infinite order, then $\dim\cV\le(2^{n-1}-1)/3$.
\item If $\dim\cV>(2^{n-1}-1)/3$, then $\Stab(\cV)$ has at most two elements, and one of the following holds.
\begin{enumerate}[label=\textup{(\alph*)}]
\item $S_\cV=\T$.
Then $\overline{\cV}=\cH$ and $\rho(\cV)=n-\log_2\dim\cV>2$.
\item After a change of local bases, $S_\cV=\T\{I,X^{\otimes n}\}$ and $X^{\otimes n}$ fixes $\cV$.
Then $\overline{\cV}$ is the fixed space of $X^{\otimes n}$, of dimension $2^{n-1}$.
Moreover
\[
\dim\cV\le\Kssw(n)\qquad\text{and}\qquad\rho(\cV)=n-1-\log_2\dim\cV>1.
\]
\end{enumerate}
\end{enumerate}
For $n\ge7$ the codes of~\cite{SSW} satisfy \textup{(b)} with $\dim\cV=\Kssw(n)$.
\end{theorem}
\begin{proof}
Put $K=\dim\cV$ and $G=\Stab(\cV)$.
In (i) we may assume that $K>2^{n-3}$.
Let $u\in G$ have order $q\ge3$ or infinite order.
By Lemma~\ref{lem:onecheck} some weight class modulo $q$ has at least $2K$ elements.
Lemma~\ref{lem:classes} gives $2K\le(2^n+1)/3$.
The right side is an odd integer, so $K\le(2^{n-1}-1)/3$.

(ii) By (i) every nonidentity element of $G$ is an involution, so $G$ is abelian.
Lemma~\ref{lem:faithful-local}(ii) excludes two distinct commuting involutions.
So $G$ has at most two elements.
If $G$ is trivial, then $\overline{\cV}=\cH$.
In this case $\rho(\cV)>2$, since $K<2^{n-2}$ by~\eqref{eq:rains}.
Otherwise let $u$ be the nonidentity element.
By Lemma~\ref{lem:onecheck} it equals $\pm Z^{\otimes n}$ in suitable local bases.
A further change of local bases, including a conjugation by $Z_1$ if needed, makes it $X^{\otimes n}$.
Then $\overline{\cV}=\Fix(X^{\otimes n})$ has dimension $2^{n-1}$, and Lemma~\ref{lem:inertia} gives $K\le\Kssw(n)<2^{n-2}$.
Hence $\rho(\cV)>1$.

The codes of~\cite{SSW} are fixed by $X^{\otimes n}$ and have dimension $\Kssw(n)$.
For $n\ge7$ this exceeds $(2^{n-1}-1)/3$, since $\binom{n-1}{(n-1)/2}\le\frac5{16}\cdot2^{n-1}$.
So part (ii) applies to them, and case~(b) holds.
\end{proof}

So a single check of order three already limits the dimension to that of $Q_n$.

\subsection{The largest codes of bounded defect}
Recall that $K_\kappa(n,2)$ is the largest dimension of a code of distance at least two with defect at most $\kappa$, and that $K_\infty(n,2)$ is the largest dimension without a condition on the defect.

\begin{corollary}\label{cor:staircase}
Let $n\ge5$ be odd.
Put $\kappa_1(n)=n-1-\log_2\Kssw(n)$ and $\kappa_2(n)=n-\log_2K_\infty(n,2)$.
Then $1<\kappa_1(n)<\kappa_2(n)$ and
\[
K_\kappa(n,2)=
\begin{cases}
(2^{n-1}-1)/3,&0\le\kappa<\kappa_1(n),\\[2pt]
\Kssw(n),&\kappa_1(n)\le\kappa<\kappa_2(n),\\[2pt]
K_\infty(n,2),&\kappa\ge\kappa_2(n).
\end{cases}
\]
As $n\to\infty$ we have $\kappa_1(n)\to1$ and $\kappa_2(n)\to2$, and the three values are asymptotic to $\frac43$, $2$ and $2$ times $\Kp(n,2)$.
\end{corollary}
\begin{proof}
Put $K_Q=(2^{n-1}-1)/3$.
The previous proof gives $\Kssw(n)>K_Q$ for $n\ge7$, and $\Kssw(5)=K_Q=5$.
Also $2^{n-3}<K_Q\le\Kssw(n)\le K_\infty(n,2)<2^{n-2}$ by~\eqref{eq:rains}.
This gives $\kappa_1(n)>1$ and $K_\infty(n,2)<2\Kssw(n)$, hence $\kappa_1(n)<\kappa_2(n)$.

Let $\cV$ have distance at least two and dimension above $K_Q$.
In case~(a) of Theorem~\ref{thm:subcodes}(ii) its defect is at least $\kappa_2(n)$.
In case~(b) its dimension is at most $\Kssw(n)$ and its defect is at least $\kappa_1(n)$.
So $K_\kappa(n,2)\le K_Q$ for $\kappa<\kappa_1(n)$ and $K_\kappa(n,2)\le\Kssw(n)$ for $\kappa<\kappa_2(n)$.
The code $Q_n$ has defect zero.
For $n\ge7$ the code of~\cite{SSW} has defect $\kappa_1(n)$, and at $n=5$ it equals $Q_5$.
A code attaining $K_\infty(n,2)$ has defect at most $n-\log_2K_\infty(n,2)=\kappa_2(n)$.
This proves the three values.
The limits follow from $\binom{n-1}{(n-1)/2}2^{1-n}\to0$ and $\Kssw(n)\le K_\infty(n,2)<2^{n-2}$.
\end{proof}

The three regimes need not have distinct values.
At $n=5$ the first two values both equal five.
Since $K_\infty(5,2)=6$~\cite{RHSS,Rains2}, the largest dimension increases to six only at $\kappa=\log_2(16/3)$.
For odd $n\ge7$ the value of $K_\infty(n,2)$ is open.
At length seven it is at least $24$ and at most $26$ by~\cite{Rains2}, and at most $25$ by the preprint~\cite{XiangSeven}.
There $Q_7$, the larger code of~\cite{SSW} and the $((7,24,2))$ code of~\cite{Rains2} have defects $0$, $\log_2(64/22)$ and $\log_2(128/24)$.

By Theorem~\ref{thm:subcodes}, every code of distance two and odd length $n\ge5$ with dimension above $\Kssw(n)$ has $\Stab(\cV)=\{I\}$.
This applies to the $((5,6,2))$, $((7,24,2))$ and $((9,96,2))$ codes of~\cite{RHSS,Rains2} and to the codes of dimension $\Kssw(n)+1$ for $n\equiv1\pmod4$ in~\cite{YCO}.
The same holds for every equivalent code, so its Pauli closure is the whole space.
In the terminology of~\cite{RV} such codes are strongly nonadditive.

For an $((n,K,2))$ code $\cV$ put $G_\cV=\{[u]\in PU(2)^n:u\cV=\cV\}$.
The kernel of the restriction $G_\cV\to PU(\cV)$ is $S_\cV/\T$.
Its image is finite by the proof of~\cite[Theorem~1]{EastinKnill}.
Thus for odd $n\ge5$ and $K>\Kssw(n)$ the group $G_\cV$ is finite and acts faithfully on the code modulo phases.
For $(n,K)=(7,25)$ this is~\cite[Lemma~6.2]{XiangSym}.
Finiteness for $K>\max\{2^{n-3},\frac12\binom n{(n-1)/2}\}$ also follows from~\cite[Sec.~2]{Tiwari}.

\section{Operations on \texorpdfstring{$Q_n$}{Qn}}\label{sec:operations}
The test for $A$ and the recovery from one erasure use the Hamming weight modulo three.
Throughout $n\ge5$ is odd and $r\in\{0,1,2\}$ is the residue of $-n$ modulo three.
The operations below are ideal.

\subsection{Syndromes}
For a stabilizer code the syndrome is the list of eigenvalues of the checks.
Noncommuting checks have no common eigenbasis.
Instead $\cH$ decomposes into isotypic components under the check group, as in~\cite{BLM}, and the code is the component of its character.
The group $\langle A,B\rangle\cong S_3$ has the trivial, the sign and the two-dimensional standard representation.
By~\eqref{eq:projection} the trivial and the sign components both have dimension $K=\dim Q_n$.
The standard component has dimension $2(2^n+1)/3$.
For $n=5$ this is $32=5+5+22$.
A one-qubit $Z_j$ commutes with $A$ and anticommutes with $B$, so it maps $Q_n$ into the sign component.
A one-qubit $X_j$ or $Y_j$ maps $Q_n$ into the standard component.
The two projections
\[
\Pi_A=\tfrac13(I+A+A^2),\qquad\Pi_B=\tfrac12(I+B)
\]
commute, because $B\Pi_AB=\Pi_A$, and their product is the projection onto $Q_n$.
We call the measurements $\{\Pi_A,I-\Pi_A\}$ and $\{\Pi_B,I-\Pi_B\}$ the \emph{acceptance tests} of the two checks.
Each $X_j$, $Y_j$ and $Z_j$ maps $Q_n$ into $Q_n^\perp$.
The checks do not commute, but their acceptance tests do.
This requires that the test for $A$ does not distinguish the two rejected eigenvalues of $A$.

\subsection{Measurements}
We count the controlled qutrit increment
\[
C_+:\ket{x}\ket q\longmapsto\ket{x}\ket{q+x\bmod3}
\qquad(x\in\{0,1\},\ q\in\Z/3\Z)
\]
and its inverse as elementary gates.

\begin{proposition}[Check measurements]\label{prop:Qn-circuits}
The acceptance test for $A$ can be done with one ancilla qutrit, one flag qubit, $n$ controlled increments, $n$ controlled decrements and one comparison gate.
The acceptance test for $B$ can be done with one ancilla qubit, $n$ CNOT gates and two Hadamard gates.
\end{proposition}
\begin{proof}
Initialize the qutrit and the flag in $\ket0\ket0$.
The $n$ increments, controlled by the data qubits, compute $\wt(x)$ modulo three.
Apply the comparison gate $\ket q\ket b\mapsto\ket q\ket{b\oplus\mathbf1_{q=r}}$.
Reverse the increments, which resets the qutrit, and measure the flag.
The Kraus operators on the data are $\Pi_A$ and $I-\Pi_A$, since $\Pi_A$ projects onto the words of weight congruent to $r$.
For $\Pi_B$ prepare an ancilla in $\ket+$, use it to control $X^{\otimes n}$ and measure it in the $X$ basis.
This gives the Kraus operators $(I\pm B)/2$.
\end{proof}

The flag can be measured, reset and reused as the control for the second test.
So the two tests together need one qutrit, one extra qubit and $3n+1$ two-body gates.

\subsection{One erasure}

\begin{proposition}[One known erasure]\label{prop:Qn-recovery}
The erasure of a known qubit of $Q_n$ is corrected exactly as follows.
Measure the Hamming weight of the remaining qubits modulo three.
Complement these qubits if the outcome is $r-1$.
Then prepare a fresh qubit in $\ket+$ and apply $n-1$ CNOT gates from it to the remaining qubits.
The measurement uses one qutrit and $n-1$ controlled increments.
Entanglement with a reference system is preserved.
\end{proposition}
\begin{proof}
Let $j$ be the erased qubit.
Index the code vectors by the words $y$ on the other $n-1$ qubits with $\wt(y)\equiv r\pmod3$, and put
\[
\ket{y_L}=\frac{\ket0_j\ket y+\ket1_j\ket{\bar y}}{\sqrt2},
\qquad U_0\ket{y_L}=\ket y,\quad U_1\ket{y_L}=\ket{\bar y}.
\]
Erasure sends a state $\varrho$ on the code to $\tfrac12U_0\varrho U_0^*+\tfrac12U_1\varrho U_1^*$.
The two terms are supported on words of weight congruent to $r$ and to $(n-1)-r\equiv r-1$.
The measurement distinguishes these two branches and reveals nothing else.
After the complementation both branches give $U_0\varrho U_0^*$.
The fresh qubit and the CNOT gates map $\ket y$ to $\ket{y_L}$.
Every step remains valid with a reference system tensored in.
\end{proof}

\subsection{Logical gates}

\begin{proposition}[Product logical gates]\label{prop:Qn-logical}
The product unitaries $u$ with $uQ_n=Q_n$ are the elements of
\[
S_{Q_n}\{Z^f:f\in\F_2^n,\ \wt(f)\text{ even}\}.
\]
Modulo $S_{Q_n}$ they form a group isomorphic to $(C_2)^{n-1}$, generated by the operators $Z_iZ_n$ with $1\le i<n$.
An even-weight $Z^f$ multiplies $\ket x+\ket{\bar x}$ by $(-1)^{f\cdot x}$.
\end{proposition}
\begin{proof}
Let $u$ be a product unitary with $uQ_n=Q_n$.
Then $u$ normalizes $\Stab(Q_n)$, which equals $\langle A,B\rangle$ by Corollary~\ref{prop:SQn}.
So it normalizes the unique subgroup $\langle A\rangle$ of order three.
Since $BAB=A^{-1}$, we may multiply $u$ by $B$ if necessary and assume that $uAu^*=A$.
Then each factor satisfies $u_jRu_j^*=c_jR$ for a scalar $c_j$.
The matrix $c_jR$ has the eigenvalues $\omega$ and $\omega^2$ only for $c_j=1$, so $u_j$ is diagonal.
Write $u=c\bigotimes_j\diag(1,t_j)$.
Then $uQ_n=Q_n$ means
\begin{equation}\label{eq:Qn-setwise-phases}
\prod_{j:x_j=1}t_j=\prod_{j:x_j=0}t_j
\qquad\text{whenever }\wt(x)\equiv-n\pmod3.
\end{equation}
The weight $w=(n-3)/2$ is allowed and lies strictly between $0$ and $n$.
Exchanging a one and a zero in words of this weight gives $t_i^2=t_j^2$.
So $t_j=\epsilon_jt$ with $\epsilon_j=\pm1$, and~\eqref{eq:Qn-setwise-phases} becomes $t^3=\prod_j\epsilon_j$.
Replacing $t$ and every $\epsilon_j$ by their negatives if necessary, both sides are one, since $n$ is odd.
Then $\diag(1,t)^{\otimes n}$ lies in $S_{Q_n}$, and the remaining factor is an even-weight $Z$ string.
Conversely every such string preserves the allowed pairs.

If $Z^f$ is a scalar on $Q_n$, its signs agree on all words of weight $w$.
The same exchanges give $f_i=f_j$ for all $i,j$.
For even-weight $f$ and odd $n$ this forces $f=0$.
So the $2^{n-1}$ strings give distinct logical actions modulo $S_{Q_n}$.
\end{proof}

\begin{remark}\label{rem:operations}
(1) Encoding and decoding circuits for $Q_5$ are in~\cite{ZGZL}.
For $Q_5$ the list of physical automorphisms in~\cite[Lemma~2]{SSW} omits $A$ and $A^2$.
Both act as the identity on $Q_5$.
A hybrid quantum--classical code built on $Q_n$ is given in~\cite[Example~8]{EKN}.

(2) The acceptance tests are not fault tolerant as they stand.
On $Q_5$ an $X$ fault on the control before the last two CNOT gates propagates to $X_4X_5$.
It exchanges the complement pairs indexed by $00010$ and $00001$, and both tests accept on their span.

(3) The gain in Theorem~\ref{thmB} concerns the dimension at a fixed length.
The stabilizer code $[[n-1,n-3,2]]$ has a higher rate, since it encodes $n-3$ qubits into $n-1$.
\end{remark}

\section{Larger distances and open questions}\label{sec:larger}
We have classified the full codes of distance two above the Pauli optimum, and we have determined the check closures of all larger codes at odd length.
Three further results are proved in the full version~\cite{TIT}.

First, there is no gain at the larger distances treated there.
We show that $K_0(n,d)=\Kp(n,d)$ for $d=3$ at every length, for $d=4$ and $n\le121$, and for $d=5$ and $n\le13$.
At these parameters a code larger than the Pauli optimum is not determined by its product checks.
Second, a code of dimension above $\Kp(n,d)$ fills less than half of every Pauli stabilizer code containing it.
This holds at every length and distance.

Third, for even $n\ge6$ the full codes of distance two and dimension above $2^{n-3}$ are classified.
Besides the stabilizer code in Theorem~\ref{thmB} there are two of them up to local equivalence, and a third one at $n=8$.
Their dimensions are $(2^{n-1}+1)/3$ and $2^{n-3}+2^{n/2-2}$, and $35$ at $n=8$.
The first of these codes is $\Fix\langle A,B\rangle$.

Two questions remain open.
Does $K_0(n,d)=\Kp(n,d)$ hold at every length for $d\ge4$?
For $d\ge3$, can a code of defect at most one have dimension above $\Kp(n,d)$?
One can also ask these questions for larger classes of checks.
Examples are products of unitaries on qudits and products of unitaries on blocks of bounded size.

\smallskip\noindent\emph{Acknowledgments.} The author thanks Markus Grassl for useful comments on earlier versions of this project.
The AI systems Claude (Anthropic) and Codex (OpenAI) were used in developing the arguments and in drafting and editing the text.

\bibliographystyle{amsplain}

\providecommand{\bysame}{\leavevmode\hbox to3em{\hrulefill}\thinspace}
\providecommand{\MR}{\relax\ifhmode\unskip\space\fi MR }
\providecommand{\MRhref}[2]{%
	\href{http://www.ams.org/mathscinet-getitem?mr=#1}{#2}
}
\providecommand{\href}[2]{#2}

\end{document}